\documentclass[10pt,twocolumn,letterpaper]{article}
\usepackage[margin=0.72in,columnsep=0.25in]{geometry}
\usepackage{microtype}
\usepackage[nocompress]{cite}
\usepackage{amsmath,amssymb,amsfonts}
\usepackage{graphicx}
\usepackage{algorithm,algorithmic}
\usepackage{multirow}
\usepackage{textcomp}

\def\BibTeX{{\rm B\kern-.05em{\sc i\kern-.025em b}\kern-.08em
    T\kern-.1667em\lower.7ex\hbox{E}\kern-.125emX}}
\usepackage{hyperref}
\hypersetup{
  colorlinks=true,
  citecolor=blue,
  linkcolor=blue,
  urlcolor=blue
}
\begin{document}

\twocolumn[{%
\begin{minipage}{\textwidth}
\raggedright\sffamily
{\LARGE\bfseries MicroAgent: Agentic Learning for Microstructure Quantification from Diffusion MRI\par}
\vspace{0.85em}
{\normalsize\bfseries
Jialan~Zheng\textsuperscript{a,\ensuremath{\dagger}}, Zihan~Li\textsuperscript{a,\ensuremath{\dagger},*},
Xun~Yuan\textsuperscript{b}, Mingxuan~Liu\textsuperscript{a},
Ziang~Wang\textsuperscript{a}, Kasidit~Anmahapong\textsuperscript{a},
Hongjia~Yang\textsuperscript{a}, Yifei~Chen\textsuperscript{a},
Rui~Li\textsuperscript{a}, Yi~Liao\textsuperscript{b},
Haibo~Qu\textsuperscript{b}, Ziyu~Li\textsuperscript{c,*},
and Qiyuan~Tian\textsuperscript{a,*}\par}
\vspace{0.65em}
{\small\setlength{\parskip}{0.2em}
\textsuperscript{a}School of Biomedical Engineering, Tsinghua Medicine, Tsinghua University, Beijing 100084, China\par
\textsuperscript{b}Department of Radiology, West China Second University Hospital, Sichuan University, Chengdu, China\par
\textsuperscript{c}Oxford Center for Integrative Neuroimaging, FMRIB, Nuffield Department of Clinical Neurosciences, University of Oxford, UK\par
\vspace{0.35em}
\textsuperscript{\ensuremath{\dagger}}These authors contributed equally to this work.\par
\textsuperscript{*}Correspondence to: Qiyuan Tian (\href{mailto:qiyuantian@tsinghua.edu.cn}{qiyuantian@tsinghua.edu.cn}), Ziyu Li (\href{mailto:ziyu.li@ndcn.ox.ac.uk}{ziyu.li@ndcn.ox.ac.uk}), and \mbox{Zihan Li (\href{mailto:zihan-li18@outlook.com}{zihan-li18@outlook.com})}.\par
}
\vspace{0.9em}
\begin{minipage}{\textwidth}
\rmfamily\small
\noindent\textbf{Abstract.} Diffusion magnetic resonance imaging (dMRI) provides a unique view of brain tissue microstructure and connectivity \textit{in vivo}. 
By exploiting shared structure in the acquired diffusion signals, self-supervised methods can improve microstructure quantification from sparsely sampled data, making quantitative dMRI more practical under clinical scan-time constraints.
However, their performance depends strongly on data-specific configuration of the input representation, network architecture, and training strategy.
We present MicroAgent, a physics-informed agentic framework that learns to design self-supervised microstructure quantification algorithms conditioned on data characteristics and target diffusion model. 
Through in-context reinforcement learning (ICRL), MicroAgent iteratively proposes and refines candidate designs in response to multidimensional reward feedback. 
Configuration-search experience, contextualized by physics-informed acquisition and image metadata, is consolidated across quantification tasks into transferable skills that guide autonomous algorithm design for unseen data.
Across four heterogeneous, highly accelerated acquisition settings, MicroAgent achieved lower diffusion tensor imaging (DTI) metric errors than conventional fitting and self-supervised methods. On the highly accelerated CHCP dataset, MicroAgent also reduced all evaluated neurite orientation dispersion and density imaging (NODDI) parameter errors.
A qualitative tumor-data experiment showed improved recovery of peritumoral white-matter trajectories from fivefold accelerated data.
ICRL achieved the highest search efficiency on a representative configuration-search task.
On the multi-resolution phantom, the learned skills reduced DTI metric errors by more than 70\% relative to the skill-free agent and generated configurations that adapted to spatial resolution.
MicroAgent addresses the configuration bottleneck in self-supervised microstructure quantification and provides a more accurate and automated approach to estimating microstructural parameters from heterogeneous datasets.
Code: \url{https://github.com/zjl21/MicroAgent}.\par\smallskip
\end{minipage}
\end{minipage}
\vspace{1.0em}
}]
 
\section{Introduction}
\label{sec:introduction}
Diffusion magnetic resonance imaging (dMRI) is the only noninvasive technique for probing tissue microstructure and connectivity \textit{in vivo}. 
By modeling the diffusion of water molecules~\cite{diffusion}, dMRI enables the estimation of local microstructural properties, including fiber orientation~\cite{dti}, orientation dispersion~\cite{noddi}, neurite density~\cite{noddi}, axonal diameter~\cite{axcaliber}, and membrane integrity~\cite{dki}.
These measurements have been widely used to study biological development~\cite{xu2026connectomeDevelopment,wang2026preadolescentTracts}, aging~\cite{korbmacher2024brainAsymmetries,peter2025whiteMatterAging}, and disease processes~\cite{bae2023glymphaticRBD}.
However, accurate microstructure quantification typically requires dense diffusion sampling and high signal quality, limiting routine clinical and large-scale use under scan-time constraints, subject motion, and protocol heterogeneity.

Self-supervised deep learning reduces these acquisition requirements by learning directly from the target acquisition without separate high-quality reference data. 
Its training objective can be constructed in two common ways. 
Signal-reconstruction objectives use a subset of the acquired measurements as training targets and predict them from the remaining measurements by exploiting spatial and q-space correlations~\cite{miner}. 
Model-based objectives instead enforce consistency between the acquired signals and signals synthesized from network-predicted parameters through a diffusion forward model~\cite{dimond,csdinr,nodf}. 
Despite eliminating the need for reference data during training, self-supervised microstructure quantification remains sensitive to dataset-specific choices of input representation, network architecture and optimization strategy~\cite{pathpinn,errorpinn}. 
These choices are difficult to validate when reference parameter maps are unavailable at deployment, motivating the use of automated deep learning (AutoDL) for configuration selection.

Existing AutoDL approaches do not offer a practical route to zero-shot configuration of self-supervised microstructure quantification for unseen dMRI data. 
Conventional AutoDL searches candidate configurations by evaluating their performance on the target data~\cite{feurer2015initializing,wei2021meta}, which is infeasible without reference parameter maps. 
Meta-learning and zero-shot AutoDL avoid direct evaluation on the target data by using historical performance records to learn mappings from acquisition and image characteristics to effective configurations~\cite{shu2023learning,ozturk2022zeroshot}. 
Building such records requires a large-scale collection of sparsely sampled dMRI data across diverse acquisition settings, which is prohibitively costly and time-consuming in medical imaging. 

Agentic large language models (LLMs) offer a promising approach to efficient configuration search.
Pretrained foundation models can reason over descriptions of deep-learning tasks, while tool-use frameworks allow them to generate structured configurations, execute experiments, and revise decisions based on feedback~\cite{react,toolformer,toolllm,hugginggpt}.
This capability may support learning from fewer configuration trials~\cite{AgentHPO,AutoMLAgent,MLAgentBench} and may be particularly beneficial for experiments in which the LLM jointly interprets natural-language representations of dMRI data characteristics, target diffusion models, and multidimensional reward feedback.
Applying agents to this problem therefore requires physics-informed task metadata, multidimensional rewards that balance fidelity, stability, efficiency, and robustness, and a mechanism for consolidating experience into reusable configuration skills~\cite{reflexion,expel,trainingfreegrpo}.

In this study, we propose MicroAgent, a physics-informed agentic framework for self-supervised microstructure quantification.
MicroAgent characterizes reference-available tasks using acquisition and image metadata, improves configuration decisions through in-context reinforcement learning with multidimensional rewards, and consolidates the resulting experience into reusable skills.
At deployment, these skills map the characteristics of an unseen, reference-free dataset with a specified diffusion model to a zero-shot configuration.
Experiments across diffusion models, datasets, and acquisition conditions demonstrate that MicroAgent accurately quantifies microstructure from sparsely sampled dMRI data, while component analyses show that its performance gains arise from the agentic learning paradigm rather than the underlying LLM.

\section{Methodology}

\subsection{Self-Supervised Microstructure Quantification}
\label{subsec:self_supervised_quantification}

Diffusion MRI-based microstructure quantification estimates tissue microstructural parameters from a set of diffusion-weighted measurements. 
For a voxel $v$ in the image domain $\Omega$, its measurements under diffusion encoding $\mathbf{q}$ and acquisition protocol $\mathcal{P}$ can be described by
\begin{equation}
    \mathbf{S}_{v}^{(\mathcal{P})}
    =
    \mathcal{F}(\boldsymbol{\theta}_{v}, \mathbf{q})
    +
    \boldsymbol{\epsilon}_{v}^{(\mathcal{P})},
    \label{eq:dmri_forward_model}
\end{equation}
where $\mathcal{F}$ is the diffusion forward model, $\boldsymbol{\theta}_{v}$ denotes its unknown parameters, and $\boldsymbol{\epsilon}_{v}^{(\mathcal{P})}$ represents acquisition-dependent noise and other effects not explicitly modeled by $\mathcal{F}$.
Here, $\mathbf{q}$ contains the diffusion encoding variables required by the forward model, whereas $\mathcal{P}$ denotes the remaining acquisition conditions that shape the observed data distribution.
Conventional voxel-wise optimization can be slow and sensitive to noise, particularly for complex diffusion models.

Self-supervised deep learning accelerates this procedure by replacing independent voxel-wise fitting with the joint optimization of a network $f_{\boldsymbol{\phi}}$, which estimates the model parameters directly from each subject's measurements using signal consistency as supervision~\cite{dimond}.
For a sampled image region $\mathcal{U}\subseteq\Omega$, the mapping is
\begin{equation}
    \hat{\boldsymbol{\theta}}_{\mathcal{U}}
    =
    f_{\boldsymbol{\phi}}
    \left(
    \mathbf{S}_{\mathcal{U}}^{(\mathcal{P})}
    \right).
\end{equation}
The predicted parameters are passed through the diffusion forward model, and the network is optimized by minimizing the discrepancy between the measured and synthesized diffusion signals:
\begin{equation}
    \hat{\boldsymbol{\phi}}_{\mathbf{q},\mathcal{P}}
    =
    \arg\min_{\boldsymbol{\phi}}
    \mathbb{E}_{\mathcal{U}\subseteq\Omega}
    \left[
    \mathcal{D}
    \left(
    \mathcal{F}
    \left(
    f_{\boldsymbol{\phi}}
    \left(
    \mathbf{S}_{\mathcal{U}}^{(\mathcal{P})}
    \right),
    \mathbf{q}
    \right)
    ,
    \mathbf{S}_{\mathcal{U}}^{(\mathcal{P})}
    \right)
    \right],
\end{equation}
where $\mathcal{D}$ denotes a generic discrepancy measure and $\mathcal{P}$ determines the acquired signals used to compute the self-supervised loss. 
Optimization against these signals implicitly encodes their acquisition-specific characteristics in the learned network parameters, enabling self-supervised quantification to accommodate different diffusion encodings and acquisition conditions through dataset-specific training.

Despite this flexibility, self-supervised quantification remains challenging. For many diffusion models, parameter estimation is an ill-posed inverse problem in which substantially different parameter combinations can produce similar signals and data-consistency losses, potentially leading to inaccurate solutions~\cite{smr}.
A suitable network architecture can mitigate this issue by restricting the search space and imposing useful implicit priors~\cite{deepdecoder}. 
For the optimization objective, relying only on data consistency can overfit the noise within the measured signal~\cite{dip}. 
Therefore, signal consistency is often balanced with explicit constraints~\cite{dki} or regularization terms~\cite{rof1992}:
\begin{equation}
    \begin{aligned}
    \hat{\boldsymbol{\phi}}_{\mathbf{q},\mathcal{P}}
    &=
    \arg\min_{\boldsymbol{\phi}}
    \mathbb{E}_{\mathcal{U}\subseteq\Omega}
    \Biggl[
    \mathcal{D}
    \left(
    \mathcal{F}
    \left(
    f_{\boldsymbol{\phi}}
    \left(
    \mathbf{S}_{\mathcal{U}}^{(\mathcal{P})}
    \right),
    \mathbf{q}
    \right),
    \mathbf{S}_{\mathcal{U}}^{(\mathcal{P})}
    \right) \\
    &+
    \sum_k \lambda_k
    \mathcal{R}_k
    \left(
    f_{\boldsymbol{\phi}}
    \left(
    \mathbf{S}_{\mathcal{U}}^{(\mathcal{P})}
    \right)
    \right)
    \Biggr].
    \end{aligned}
\end{equation}
Here, $\mathcal{R}_k$ represents optional regularization terms applied to the predicted parameter maps, such as parameter-range constraints or spatial smoothness, and the weights $\lambda_k$ balance data consistency and regularization. 
Similar to Deep Image Prior~\cite{dip}, early stopping can also be used to avoid fitting noise. 
As a result, in self-supervised quantification, the choice of training configuration $\mathbf{c}$, including network architecture and optimization strategy, affects quantification performance, so we use
\begin{equation}
    \mathcal{A}
    =
    \mathcal{Q}
    \left(
    \mathbf{S}_{\Omega}^{(\mathcal{P})},
    \mathbf{q},
    \mathcal{F},
    \mathbf{c}
    \right)
\label{eq:self_supervised_quantification}
\end{equation}
to represent the complete training and inference process, where $\mathcal{A}$ denotes the collection of computational states and outputs produced throughout this process (Fig.~\ref{fig:framework}(c)).

\subsection{Training-Free Learning in Agentic LLMs}

Existing training-free learning approaches offer an efficient route for adapting LLM agents without model retraining.
An LLM call can be represented as a conditional generator $\pi_{\boldsymbol{\psi}}$ that produces an output $y$ from a task state $s$, task-specific information $\mathcal{I}$, and reusable memory $\mathcal{M}$:
\begin{equation}
    y \sim \pi_{\boldsymbol{\psi}}
    \left(\cdot \mid s, \mathcal{I}, \mathcal{M} \right),
\label{eq:LLM}
\end{equation}
where $\boldsymbol{\psi}$ denotes the model parameters. 
Instead of updating $\boldsymbol{\psi}$ as in conventional training or fine-tuning, training-free learning keeps $\boldsymbol{\psi}$ fixed and modifies $\mathcal{I}$ and $\mathcal{M}$.
This formulation has low adaptation cost, applies to closed-source LLMs accessible only through inference interfaces, and preserves the general capabilities of the pretrained model~\cite{trainingfreegrpo}. 

In-context adaptation changes the task-specific information $\mathcal{I}$ provided to the agent. 
This can be done manually through prompt engineering~\cite{promptreport}, for example by specifying reasoning templates~\cite{chainofthought, react}, providing task-specific demonstrations~\cite{rethinkingdemonstrations}, or assigning role descriptions~\cite{roleplayprompting}. 
It can also be revised by the agent itself using feedback from previous attempts~\cite{reflexion,selfrefine,critic,song2026reward}.
At attempt $t$ of task $i$, the Actor generates an output $y_{i,t}$, such as a structured response or an action sequence. 
The environment executes this output and returns feedback, which is either passed directly to the Actor for the next attempt~\cite{song2026reward} or first evaluated by another LLM~\cite{reflexion,selfrefine,critic}. 
The resulting feedback $u_{i,t}$ is appended to the Actor's task-specific information:
\begin{equation}
    \mathcal{I}_{i,t+1}
    =
    \mathcal{I}_{i,t}
    \Vert
    u_{i,t},
    \label{eq:in_context_update}
\end{equation}
where $\Vert$ denotes context concatenation.
As in-context adaptation operates by updating task-specific information, the resulting adaptation is generally confined to the current task.

Memory-based adaptation changes the reusable memory $\mathcal{M}$ across tasks.
This can be done manually by constructing persistent knowledge sources for the agent, such as retrieval corpora~\cite{rag} or skill documents~\cite{anthropicskills}. 
The agent can also update the memory automatically based on the accumulated experience~\cite{expel, trainingfreegrpo}. 
After completing task $i$, another LLM evaluates the task state $s_i$, the sequence of Actor outputs $\{y_{i,t}\}_t$, and the resulting feedback $\{u_{i,t}\}_t$ to produce a reusable insight $\xi_i$.
The generated insight is then incorporated into the Actor's memory:
\begin{equation}
\mathcal{M}_{i+1}
=
\mathcal{U}^{\mathrm{mem}}
\left(
\mathcal{M}_i,
\xi_i
\right),
\label{eq:memory_update}
\end{equation}
where $\mathcal{U}^{\mathrm{mem}}$ may add a new item, modify an existing item, or adjust the priority of stored knowledge~\cite{expel}. By updating reusable memory across tasks, memory-based adaptation can influence the Actor's behavior on future tasks.

\subsection{MicroAgent Framework}
\label{subsec:aid_quant_framework}

\begin{figure}[!t]
    \centering
    \includegraphics[width=\columnwidth]{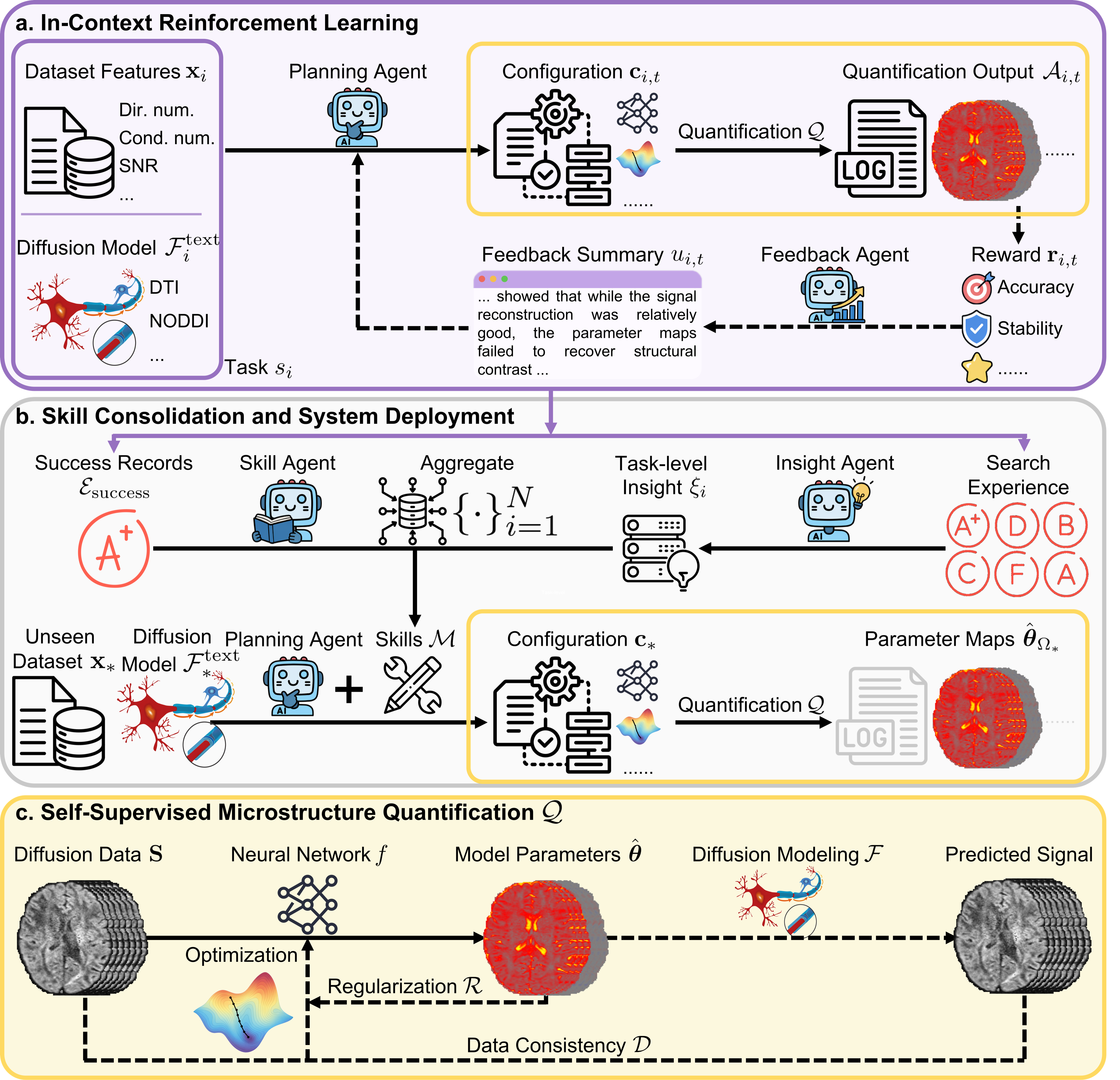}
    \caption{Overview of the MicroAgent framework. (a) During in-context reinforcement learning, the Planning Agent proposes configurations for each task. The self-supervised microstructure quantification pipeline executes each configuration. The resulting multidimensional rewards are summarized as feedback to guide the next proposal. (b) After searching across tasks, the Insight and Skill Agents consolidate successful experiences into reusable Planning Agent skills, which enable zero-shot configuration of unseen datasets. (c) The self-supervised microstructure quantification process (Section~\ref{subsec:self_supervised_quantification}) uses a neural network to estimate model parameters and optimizes the network through data consistency between the acquired and forward-model-synthesized diffusion signals, together with optional regularization.}
    \label{fig:framework}
\end{figure}

MicroAgent is a physics-informed framework that uses a training-free agentic learning process (Fig.~\ref{fig:framework}(a)--(b)) to learn reusable strategies for task-conditioned configuration of self-supervised microstructure quantification (Fig.~\ref{fig:framework}(c)).
It employs four role-specific agents that share the same LLM backbone (GPT-5.5 in this study) and operate in a two-stage workflow.
During in-context reinforcement learning (ICRL), the Planning and Feedback Agents accumulate experience through iterative configuration and evaluation within each task. 
Subsequently, the Insight and Skill Agents consolidate the accumulated experience into reusable skills, which are incorporated into the Planning Agent's memory for deployment on unseen datasets.

To describe the self-supervised quantification problem to the LLM, MicroAgent represents task $i$ using the state
\begin{equation}
    s_i
    =
    \left\{
    \mathbf{x}_i,
    \mathcal{F}_i^{\mathrm{text}}
    \right\}.
    \label{eq:aid_quant_state}
\end{equation}
Here, $\mathbf{x}_i$ summarizes five groups of metadata derived from the acquired measurements $\mathbf{S}_{\Omega_i}^{(\mathcal{P}_i)}$, diffusion encoding $\mathbf{q}_i$, and acquisition protocol $\mathcal{P}_i$ (i.e., diffusion encoding, spatial characteristics, signal distribution, tissue composition, and acquisition conditions), without directly providing privacy-sensitive raw diffusion images to the LLM.
$\mathcal{F}_i^{\mathrm{text}}$ provides a natural-language description of the diffusion forward model $\mathcal{F}_i$, specifying its mathematical formulation and the parameters to be estimated.

At attempt $t$ in task $i$, the Planning Agent generates a quantification configuration $\mathbf{c}_{i,t}$.
The search space for $\mathbf{c}_{i,t}$ comprises five categories of configuration decisions: data preprocessing (e.g., signal normalization and augmentation), input representation (e.g., slice-wise, token-like or coordinate-based representations), network architecture (e.g., spatial networks or neural operators), optimization strategy (e.g., optimizer and learning-rate schedule), and loss design (e.g., spatial or latent regularization).
The generated configuration $\mathbf{c}_{i,t}$ is then used to execute the quantification process $\mathcal{Q}(\mathbf{S}_{\Omega_i}^{(\mathcal{P}_i)},\mathbf{q}_i,\mathcal{F}_i,\mathbf{c}_{i,t})$.

MicroAgent adapts the Planning Agent during ICRL by updating its task-specific information $\mathcal{I}_{i,t}$ with reward-guided feedback~\cite{song2026reward}.
After each configuration $\mathbf{c}_{i,t}$ is executed, it is evaluated using multidimensional rewards $\mathbf{r}_{i,t}$ that characterize optimization efficiency (e.g., the number of epochs required for convergence), training stability (e.g., fluctuations in validation loss), model complexity (e.g., the number of trainable parameters), and parameter-estimation accuracy (e.g., errors relative to reference parameter maps). 
Reward changes relative to the preceding attempt, historical best, and historical mean are retained. 
Selected training-log fragments are also retained to describe the training and validation trajectories and identify signs of convergence or instability.
The Feedback Agent summarizes and organizes this information into feedback $u_{i,t}$ for the next attempt, highlighting observations that may inform subsequent configuration decisions. 
Following Eq.~\eqref{eq:in_context_update}, the feedback is appended to the Planning Agent's task-specific information $\mathcal{I}_{i}$. 
During ICRL, the Planning Agent's memory $\mathcal{M}$ is left empty to encourage diverse configuration proposals without constraints from previously learned skills. 
The within-task search continues until a predefined maximum number of attempts is reached.
The complete configuration search space and reward definitions are provided in the accompanying source code (\url{https://github.com/zjl21/MicroAgent}).

MicroAgent further adapts the Planning Agent through skill consolidation, which constructs reusable memory from completed ICRL trajectories across tasks. 
For each task $i$, the Insight Agent produces the insight $\xi_i$ from the completed ICRL trajectory. 
For each parameter, the mean absolute error (MAE) was computed across voxels within the mask, and the resulting relative MAEs were averaged across parameters to obtain the mean relative MAE.
Attempts were selected according to this metric and retained as successful records $\mathcal{E}_{\mathrm{success}}$, each containing a configuration $\mathbf{c}_{i,t}$ and its corresponding mean relative MAE.
After all ICRL tasks are completed, the Skill Agent consolidates the task-level insights $\xi_i$ and successful records $\mathcal{E}_{\mathrm{success}}$ into the reusable Planning Agent memory $\mathcal{M}_{\mathrm{learned}}$, which comprises reusable skills represented as structured natural-language rules that encode configuration heuristics conditioned on task characteristics.
For an unseen dataset for which reference parameter maps are unavailable, MicroAgent combines its dataset characteristics $\mathbf{x}_*$ with the specified target diffusion model $\mathcal{F}_*^{\mathrm{text}}$ to construct the corresponding task state $s_*$, and performs zero-shot configuration generation using the initial task-specific information $\mathcal{I}_{*,0}$ and learned memory $\mathcal{M}_{\mathrm{learned}}$:
\begin{equation}
    \mathbf{c}_*
    \sim
    \pi_{\boldsymbol{\psi}}
    \left(
    \cdot
    \mid
    s_*,
    \mathcal{I}_{*,0},
    \mathcal{M}_{\mathrm{learned}}
    \right).
    \label{eq:aid_quant_zero_shot}
\end{equation}
The generated configuration is then used to perform self-supervised microstructure quantification $\mathcal{Q}(\mathbf{S}_{\Omega_*}^{(\mathcal{P}_*)},\allowbreak\mathbf{q}_*,\allowbreak \mathcal{F}_*,\allowbreak \mathbf{c}_*)$, yielding the estimated parameter maps $\hat{\boldsymbol{\theta}}_{\Omega_*}$.

\section{Experiments}
\label{sec:experiments}

\subsection{Diffusion Models for Microstructure Quantification}
\label{subsec:quantification_implementation}

We evaluated MicroAgent using two diffusion forward models: diffusion tensor imaging (DTI)~\cite{dti} and neurite orientation dispersion and density imaging (NODDI)~\cite{noddi}.

DTI characterizes anisotropic water diffusion using a second-order diffusion tensor $\mathbf{D}$. At each voxel, given the baseline signal $S_0$, diffusion weighting $b$, and gradient direction $\mathbf{g}$, the diffusion-weighted signal is modeled as
\begin{equation}
    \hat{S}^{\mathrm{DTI}}(b,\mathbf{g})
    =
    S_0
    \exp
    \left(
    -b\mathbf{g}^{\mathsf{T}}\mathbf{D}\mathbf{g}
    \right).
\end{equation}
The unknown DTI parameters to be estimated are
\begin{equation}
    \boldsymbol{\theta}^{\mathrm{DTI}}
    =
    \left\{
    S_0,\mathbf{D}
    \right\}.
\end{equation}
Tensor-derived parameter maps (e.g., fractional anisotropy (FA), radial diffusivity (RD)) were subsequently computed from $\mathbf{D}$.

NODDI models the signal at each voxel using intracellular, extracellular, and isotropic compartments:
\begin{equation}
    \begin{aligned}
    \hat{S}^{\mathrm{NODDI}}(b,\mathbf{g})
    =
    S_0
    \big[
    &(1-f_{\mathrm{iso}})
    \big(
    f_{\mathrm{ic}}E_{\mathrm{ic}}(b,\mathbf{g})\\
    &+(1-f_{\mathrm{ic}})E_{\mathrm{ec}}(b,\mathbf{g})
    \big) 
    +f_{\mathrm{iso}}E_{\mathrm{iso}}(b)
    \big],
    \end{aligned}
\end{equation}
where $f_{\mathrm{ic}}$ and $f_{\mathrm{iso}}$ denote the intracellular and isotropic volume fractions, respectively. Neurite orientations in the anisotropic compartments follow the Watson distribution
\begin{equation}
    p(\mathbf{u}\mid\mathbf{n},\kappa)
    =
    M\!\left(\frac{1}{2},\frac{3}{2},\kappa\right)^{-1}
    \exp\!\left[\kappa(\mathbf{n}^{\mathsf{T}}\mathbf{u})^2\right],
\end{equation}
where $\mathbf{u}$ is a neurite orientation, $\mathbf{n}$ is the principal direction, $\kappa\geq0$ is the concentration parameter, and $M$ is a confluent hypergeometric function. The unknown NODDI parameters to be estimated are
\begin{equation}
    \boldsymbol{\theta}^{\mathrm{NODDI}}
    =
    \left\{
    f_{\mathrm{iso}},f_{\mathrm{ic}},\kappa,\mathbf{n}
    \right\}.
\end{equation}
The orientation dispersion index (ODI) is derived from $\kappa$ as
\begin{equation}
    \mathrm{ODI}
    =
    \frac{2}{\pi}
    \arctan\!\left(\frac{1}{\kappa}\right).
\end{equation}

\subsection{Datasets and Preprocessing}
\label{subsec:datasets}

Six datasets were used to construct the agentic-learning tasks, including four public datasets (ADNI~\cite{reid2017adni3}, SLIM~\cite{liu2017slim}, HCP-3T~\cite{sotiropoulos2013hcp}, and HCP-7T~\cite{vu2015hcp7t}) and two in-house datasets (WCSUH-Adolescent and THU-5T).
One representative subject from each dataset was used. The public datasets were used in their officially preprocessed form. 
For the two in-house datasets, susceptibility-induced distortions, eddy-current artifacts, and subject motion were corrected using FSL \textit{topup}~\cite{topup} and \textit{eddy}~\cite{eddy}. 
The in-house studies were approved by the respective institutional ethics committees, and written informed consent was obtained from all participants.

External evaluation used two public datasets (CHCP~\cite{CHCP} and Ghent-Tumor~\cite{tumor}), native in-house multiple-resolution dMRI data~\cite{MRes} (MRes), and phantoms derived from the native MRes data (MRes-phantom).
The acquisition of the native MRes data was approved by the Tsinghua University Institutional Review Board, and written informed consent was obtained from all participants.
The CHCP data were used in their officially preprocessed form.
For the Ghent-Tumor and MRes data, susceptibility-induced distortions, eddy-current artifacts, and subject motion were corrected using FSL \textit{topup} and \textit{eddy}.
The corrected Ghent-Tumor images were then resampled to 1.5-mm isotropic resolution to facilitate subsequent tractography.
To generate the MRes-phantom, diffusion-weighted signals were synthesized from the reference DTI parameter maps using the DTI forward model, after which Rician noise was added at a signal-to-noise ratio of 30.
All external-evaluation datasets remained unseen during agentic learning.
Table~\ref{tab:datasets} summarizes the acquisition characteristics and fitted models for the agentic-learning and external-evaluation datasets.

\begin{table*}[t]
\caption{Datasets used for agentic learning and external evaluation.}
\label{tab:datasets}
\centering
\scriptsize
\setlength{\tabcolsep}{2.5pt}
\renewcommand{\arraystretch}{1.15}
\begin{tabular}{p{1.65cm}p{2.3cm}p{1.75cm}p{3.5cm}p{2.7cm}p{2.9cm}p{1.7cm}}
\hline
 & Dataset & Source & Scanner & Voxel size (mm$^3$) & $b$-values (s/mm$^2$) & Model \\
\hline
\multirow{6}{1.65cm}{\centering Agentic learning}
& HCP-3T & Public & Siemens 3.0 T & $1.25^3$ & 0, 1000, 2000, 3000 & DTI, NODDI \\
& HCP-7T & Public & Siemens 7.0 T & $1.05^3$ & 0, 1000, 2000 & DTI, NODDI \\
& ADNI & Public & Siemens 3.0 T & $2.0^3$ & 0, 1000 & DTI \\
& SLIM & Public & Siemens 3.0 T & $2.0^3$ & 0, 1000 & DTI \\
& WCSUH-Adolescent & In-house & Siemens 3.0 T & $0.9\times0.9\times3.0$ & 0, 1000 & DTI \\
& THU-5T & In-house & United Imaging 5.0 T & $2.0^3$ & 0, 1000 & DTI \\
\hline
\multirow{4}{1.65cm}{\centering External evaluation}
& CHCP & Public & Siemens 3.0 T & $1.5^3$ & 0, 1000, 2000 & DTI, NODDI \\
& Ghent-Tumor & Public & Siemens 3.0 T & $2.5^3$ & 0, 1200 & DTI \\
& MRes & In-house & Siemens 3.0 T & $0.96^3$, $1.50^3$, $2.00^3$ & 0, 1000 & DTI \\
& MRes-phantom & In-house & Synthetic & $0.96^3$, $1.50^3$, $2.00^3$ & 0, 1000 & DTI \\
\hline
\end{tabular}
\end{table*}

Reference DTI parameter maps were obtained from the full single-shell acquisitions using ordinary least-squares (OLS) tensor fitting (with prior denoising of the MRes data). 
Reference NODDI maps were estimated from the full multi-shell acquisitions using the MATLAB NODDI Toolbox. 
Sparse DTI inputs were constructed by retaining the first acquired $b=0$ image and six directions at $b=1000$~s/mm$^2$ (or at $b=1200$~s/mm$^2$ for the Ghent-Tumor dataset) from each subject's full acquisition, whereas sparse NODDI inputs retained one $b=0$ image and six directions at each of $b=1000$ and $2000$~s/mm$^2$. 

\subsection{Performance Evaluation}

To evaluate MicroAgent's microstructure quantification performance from sparse dMRI inputs, we compared it with the conventional fitting methods OLS for DTI and AMICO~\cite{AMICO} for NODDI, the spherical-harmonic interpolation method (SH)~\cite{SH}, and the self-supervised deep learning methods CSD-INR~\cite{csdinr}, NODF-HashEnc~\cite{nodf}, and MINeR~\cite{miner}. 
For each self-supervised baseline, we used the configuration provided with its official implementation, as optimized by the original authors.
Except for their method-specific decoders, these self-supervised baselines can be viewed as expert-designed configurations within the search space of $\mathbf{c}$, enabling us to compare MicroAgent-generated configurations with established configurations for self-supervised microstructure quantification.

Microstructure quantification was evaluated using sparse dMRI inputs from 21 CHCP subjects for both DTI and NODDI and from 10 MRes subjects for DTI at each of the three spatial resolutions.
Quantification accuracy was assessed quantitatively using the MAE between the estimated and reference parameter maps within the white-matter mask, separately for each parameter and subject.
MicroAgent was compared with each competing method using two-sided paired Wilcoxon signed-rank tests, with Holm correction across the prespecified method comparisons. 
Holm-adjusted $p<0.05$ was considered statistically significant. 
Estimated parameter maps and their corresponding difference maps relative to the references were also visually compared to characterize spatial error patterns.

As a qualitative clinical feasibility analysis, peritumoral tractography was performed on a patient with a WHO grade~I meningioma in the Ghent-Tumor dataset using diffusion tensors estimated from sparsely sampled dMRI data. 
Whole-brain tractography was performed using fiber assignment by continuous tracking (FACT)~\cite{FACT} with anatomically constrained seeding (ACT)~\cite{ACT}, and the right superior longitudinal fasciculus was isolated using two inclusion regions from the JHU atlas~\cite{AFQ}. 
Tractograms derived from the different tensor estimates were qualitatively compared with the full-acquisition reference.

\subsection{Agentic Learning Analysis}

To identify the sources of MicroAgent's performance, we analyzed two stages of MicroAgent: configuration search with ICRL in agentic learning and skill-guided configuration generation for unseen datasets.

We first compared ICRL with two AutoDL search methods, Random Search~\cite{bergstra2012random} and the tree-structured Parzen estimator (TPE)~\cite{bergstra2011algorithms}, as well as with the Planning Agent without feedback, on a DTI quantification task using sparsely sampled HCP-3T data. 
All methods searched the same configuration space under a common budget of 20 counted configuration trials. 
Random Search and TPE shared the same trials during the initial warm-up phase until eight trials had yielded valid numerical objective values, satisfying the TPE warm-up threshold. 
Search efficiency was quantified by the best-so-far mean relative MAE and the area under the MAE curve (AUMAE), with lower values indicating more efficient search.

We next evaluated the contribution of the consolidated skills using sparse inputs from 10 subjects in the 0.96-mm MRes-phantom dataset, whose spatial resolution was not encountered during agentic learning. 
We compared configurations generated by the GPT-5.5 Planning Agent with or without learned skills against direct reuse of either the globally best DTI configuration across all agentic-learning attempts or the best configuration from the most similar agentic-learning task, identified using a predefined similarity metric based on dataset features.
To assess whether the performance depended on the LLM backbone, we further provided the same learned skills to DeepSeek V4 Pro and Claude Opus 5 in place of GPT-5.5.

Finally, we tested whether MicroAgent generated dataset-adaptive configurations using the 10 MRes-phantom subjects at each of the 0.96-, 1.50-, and 2.00-mm resolutions. 
A configuration was generated separately for each resolution and then applied to the phantoms at all three resolutions, forming a cross-resolution transfer matrix.
For each evaluated resolution, off-diagonal performance was expressed as the percentage increase in MAE relative to the matched configuration generated for that resolution, thereby quantifying the cost of transferring a configuration across spatial resolutions.

\section{Results}

\subsection{Generalization to Unseen Data}

\begin{figure}[!h]
    \centering
    \includegraphics[width=\columnwidth]{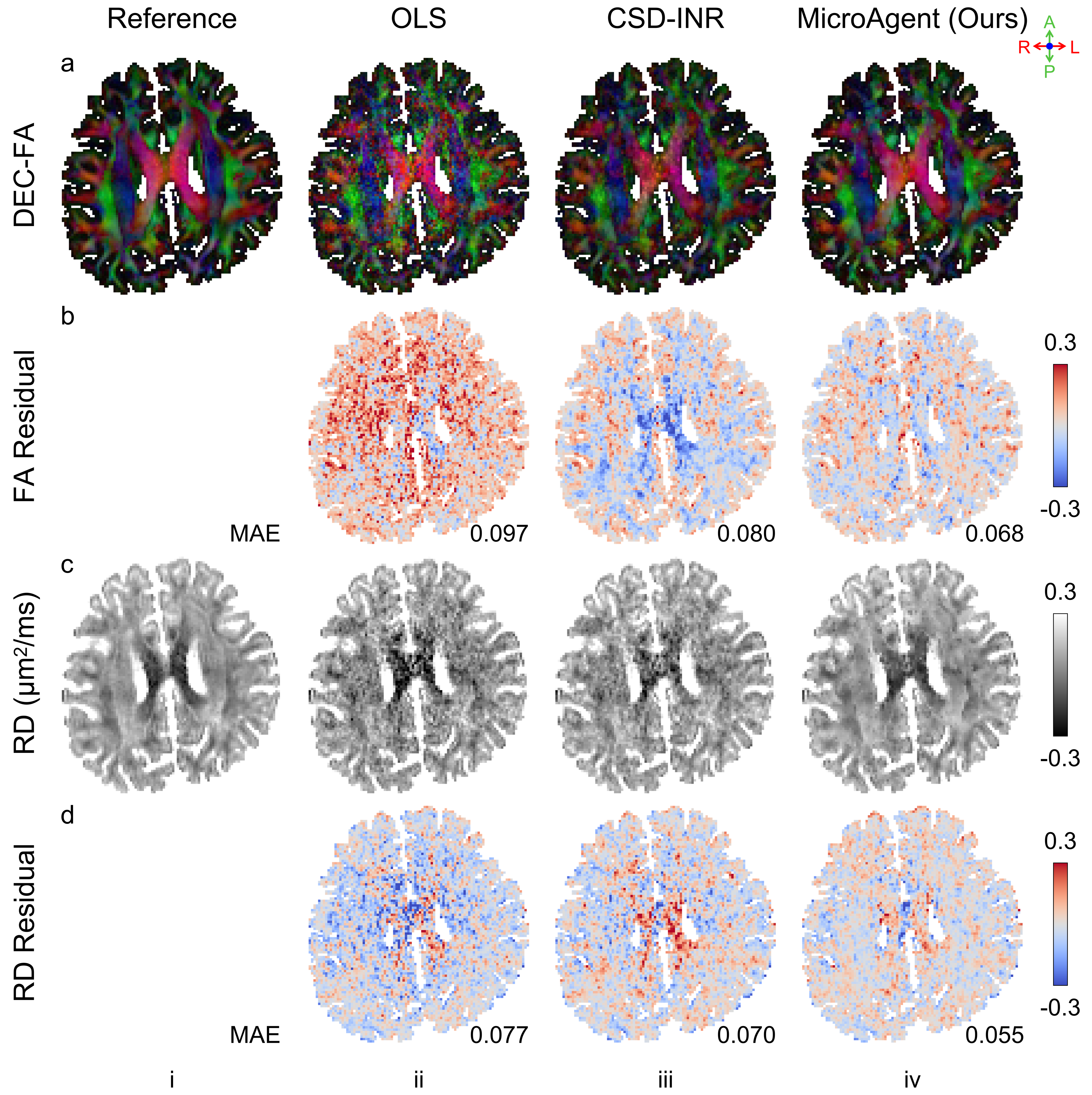}
    \caption{Qualitative comparison of DTI parameter estimation on the CHCP dataset. Exemplar axial fractional anisotropy maps color-encoded by the principal eigenvector (DEC-FA, a) and radial diffusivity maps (RD, c), derived from diffusion tensors estimated using ordinary least squares (OLS) from the full single-shell data (reference, i) and using OLS, CSD-INR, and MicroAgent from 15-fold accelerated data subsets (ii--iv), respectively, are shown for a representative subject. Corresponding difference maps relative to the reference are shown for FA (b) and RD (d). Numbers denote the mean absolute error (MAE) within the white-matter mask.}
    \label{fig:dti_map}
\end{figure}

\begin{figure*}[t]
    \centering
    \includegraphics[width=\textwidth]{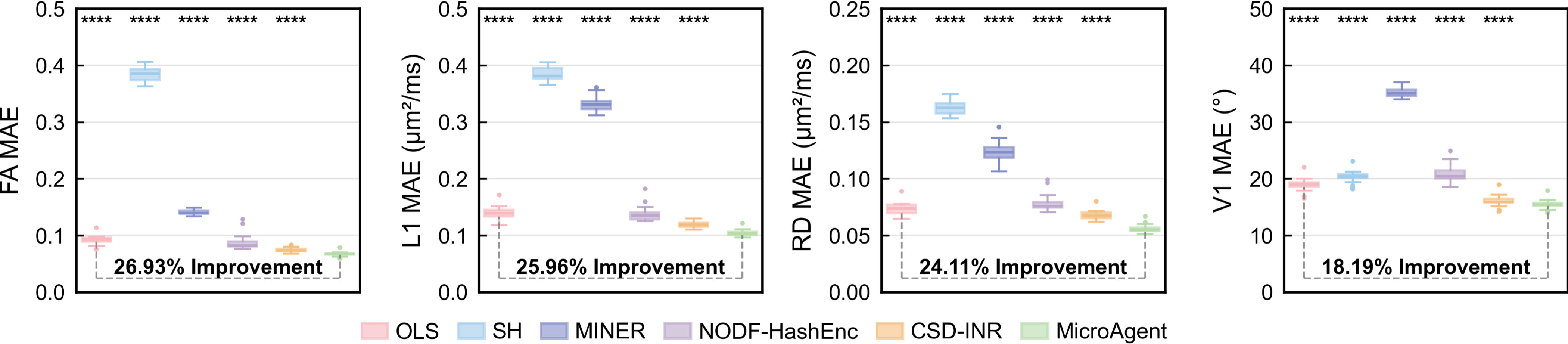}
    \caption{Quantitative comparison of DTI parameter estimation on the CHCP dataset. Mean absolute errors (MAEs) of fractional anisotropy (FA), primary eigenvalue (L1), radial diffusivity (RD), and primary eigenvector (V1) relative to the reference, and their percentage reductions compared with baseline OLS MAEs, are shown for 21 subjects. Box plots illustrate the distribution of metric values, where the midline represents the median, box edges indicate the first and third quartiles, and whiskers extend to 1.5 times the interquartile range (IQR), with outliers plotted individually. Asterisks indicate differences between MicroAgent and each other method (two-sided paired Wilcoxon signed-rank tests with Holm correction; $^{****}$Holm-adjusted $p<0.0001$).}
    \label{fig:dti_mae}
\end{figure*}

On the unseen CHCP dataset, MicroAgent outperformed conventional fitting and self-supervised learning methods for DTI parameter estimation. 
Under 15-fold acceleration, OLS estimates were strongly affected by noise, whereas CSD-INR exhibited systematic bias. 
By contrast, MicroAgent recovered parameter maps with low noise, no apparent systematic bias, and the smallest residual errors (Fig.~\ref{fig:dti_map}). 
Quantitatively, MicroAgent achieved significantly lower MAEs than OLS, SH, MINeR, NODF-HashEnc, and CSD-INR across all four DTI parameters (all Holm-adjusted $p<0.0001$). Relative to OLS, the MAE reductions exceeded 18\% in each case (Fig.~\ref{fig:dti_mae}).

On the unseen native MRes dataset, MicroAgent achieved the lowest MAEs among all evaluated methods for all four DTI parameters at each of the 0.96-, 1.50-, and 2.00-mm spatial resolutions (all Holm-adjusted $p<0.01$).
The advantage of MicroAgent over OLS became more pronounced as spatial resolution increased (Table~\ref{tab:mres_dti_mae}).

\begin{table}[!t]
\caption{Quantitative comparison of DTI parameter estimation on the MRes dataset.}
\label{tab:mres_dti_mae}
\centering
\scriptsize
\setlength{\tabcolsep}{1.2pt}
\renewcommand{\arraystretch}{1.05}
\resizebox{\columnwidth}{!}{%
\begin{tabular}{llr@{ $\pm$ }lr@{ $\pm$ }lr@{ $\pm$ }lr@{ $\pm$ }l}
\hline
Resolution & Method & \multicolumn{2}{c}{FA} & \multicolumn{2}{c}{L1 ($\mu\mathrm{m}^2/\mathrm{ms}$)} & \multicolumn{2}{c}{RD ($\mu\mathrm{m}^2/\mathrm{ms}$)} & \multicolumn{2}{c}{V1 ($^\circ$)} \\
\hline
\multirow{6}{*}{0.96 mm} & \rule{0pt}{2.4ex}OLS & 0.215 & 0.013$^{**}$ & 0.474 & 0.086$^{**}$ & 0.201 & 0.021$^{**}$ & 29.09 & 1.28$^{**}$ \\
& SH & 0.367 & 0.014$^{**}$ & 0.389 & 0.011$^{**}$ & 0.177 & 0.008$^{**}$ & 29.87 & 1.18$^{**}$ \\
& MINeR & 0.272 & 0.032$^{**}$ & 0.331 & 0.020$^{**}$ & 0.177 & 0.010$^{**}$ & 35.65 & 1.70$^{**}$ \\
& NODF-HashEnc & 0.160 & 0.010$^{**}$ & 0.290 & 0.027$^{**}$ & 0.145 & 0.008$^{**}$ & 28.56 & 1.26$^{**}$ \\
& CSD-INR & 0.102 & 0.008$^{**}$ & 0.157 & 0.009$^{**}$ & 0.123 & 0.008$^{**}$ & 18.80 & 1.80$^{**}$ \\
& MicroAgent & \bfseries 0.078 & \bfseries 0.004 & \bfseries 0.125 & \bfseries 0.007 & \bfseries 0.064 & \bfseries 0.005 & \bfseries 15.45 & \bfseries 0.92 \\
\hline
\multirow{6}{*}{1.50 mm} & \rule{0pt}{2.4ex}OLS & 0.120 & 0.005$^{**}$ & 0.164 & 0.008$^{**}$ & 0.088 & 0.003$^{**}$ & 21.31 & 1.19$^{**}$ \\
& SH & 0.357 & 0.012$^{**}$ & 0.351 & 0.010$^{**}$ & 0.148 & 0.003$^{**}$ & 23.97 & 0.84$^{**}$ \\
& MINeR & 0.307 & 0.012$^{**}$ & 0.323 & 0.011$^{**}$ & 0.136 & 0.005$^{**}$ & 32.82 & 1.51$^{**}$ \\
& NODF-HashEnc & 0.092 & 0.004$^{**}$ & 0.138 & 0.006$^{**}$ & 0.081 & 0.003$^{**}$ & 22.08 & 1.05$^{**}$ \\
& CSD-INR & 0.073 & 0.004$^{**}$ & 0.118 & 0.005$^{**}$ & 0.074 & 0.003$^{**}$ & 16.68 & 1.39$^{**}$ \\
& MicroAgent & \bfseries 0.067 & \bfseries 0.002 & \bfseries 0.093 & \bfseries 0.002 & \bfseries 0.049 & \bfseries 0.002 & \bfseries 13.38 & \bfseries 0.33 \\
\hline
\multirow{6}{*}{2.00 mm} & \rule{0pt}{2.4ex}OLS & 0.070 & 0.003$^{**}$ & 0.097 & 0.003$^{**}$ & 0.053 & 0.002$^{**}$ & 14.08 & 1.47$^{**}$ \\
& SH & 0.341 & 0.011$^{**}$ & 0.325 & 0.009$^{**}$ & 0.142 & 0.004$^{**}$ & 19.18 & 0.85$^{**}$ \\
& MINeR & 0.298 & 0.012$^{**}$ & 0.304 & 0.012$^{**}$ & 0.125 & 0.006$^{**}$ & 29.54 & 1.41$^{**}$ \\
& NODF-HashEnc & 0.155 & 0.018$^{**}$ & 0.186 & 0.055$^{**}$ & 0.110 & 0.024$^{**}$ & 30.28 & 11.1$^{**}$ \\
& CSD-INR & 0.070 & 0.007$^{**}$ & 0.108 & 0.010$^{**}$ & 0.055 & 0.003$^{**}$ & 12.76 & 1.59$^{**}$ \\
& MicroAgent & \bfseries 0.050 & \bfseries 0.001 & \bfseries 0.073 & \bfseries 0.002 & \bfseries 0.043 & \bfseries 0.002 & \bfseries 10.93 & \bfseries 0.31 \\
\hline
\end{tabular}}
\par\vspace{3pt}
\noindent\parbox{\columnwidth}{\scriptsize Values are shown as mean $\pm$ standard deviation. Bold indicates the lowest displayed mean. Asterisks denote paired Wilcoxon comparisons with MicroAgent after Holm correction within each resolution and parameter: $^{**}p<0.01$.}
\vspace{-3pt}
\end{table}

\begin{figure}[!t]
    \centering
    \includegraphics[width=\columnwidth]{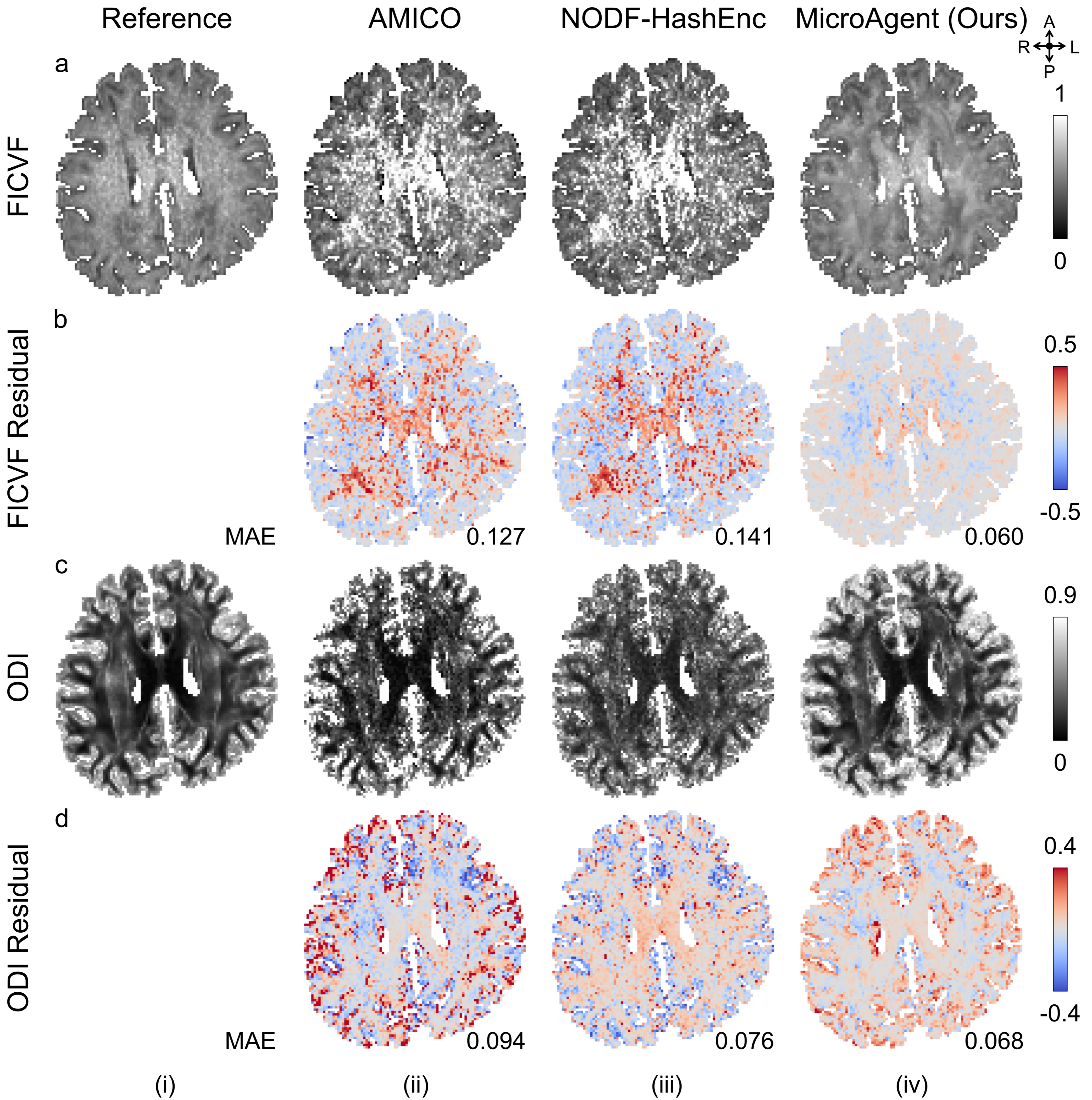}
    \caption{Qualitative comparison of NODDI parameter estimation on the CHCP dataset. Exemplar axial intracellular volume fraction (FICVF, a) and orientation dispersion index (ODI, c) maps, estimated using the NODDI Toolbox from the full multi-shell data (reference, i) and using the other methods from 15-fold accelerated data subsets (ii--iv), respectively, are shown for a representative subject. Corresponding difference maps relative to the reference are shown for FICVF (b) and ODI (d). Numbers denote the mean absolute error (MAE) within the white-matter mask.}
    \label{fig:noddi_map}
\end{figure}

\begin{figure*}[t]
    \centering
    \includegraphics[width=\textwidth]{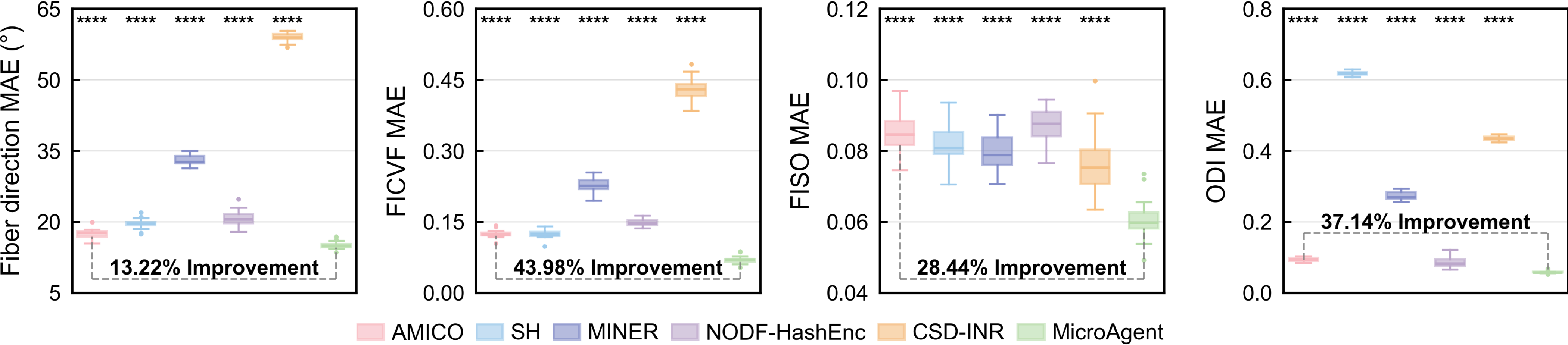}
    \caption{Quantitative comparison of NODDI parameter estimation on the CHCP dataset. Mean absolute errors (MAEs) of fiber direction, intracellular volume fraction (FICVF), isotropic volume fraction (FISO), and orientation dispersion index (ODI) relative to the reference, and their percentage reductions compared with baseline AMICO MAEs, are shown for 21 subjects. Box plots illustrate the distribution of metric values, where the midline represents the median, box edges indicate the first and third quartiles, and whiskers extend to 1.5 times the interquartile range (IQR), with outliers plotted individually. Asterisks indicate differences between MicroAgent and each other method (two-sided paired Wilcoxon signed-rank tests with Holm correction; $^{****}$Holm-adjusted $p<0.0001$).}
    \label{fig:noddi_mae}
\end{figure*}

MicroAgent similarly outperformed conventional fitting and self-supervised learning methods for more complicated NODDI parameter estimation on the unseen CHCP dataset. 
Under 15-fold acceleration, AMICO and NODF-HashEnc produced pronounced noise and spatially structured errors in the estimated FICVF and ODI maps, whereas MicroAgent yielded estimates that closely matched the full-acquisition reference with substantially smaller residuals (Fig.~\ref{fig:noddi_map}).
Quantitatively, MicroAgent achieved significantly lower MAEs than AMICO, SH, MINeR, NODF-HashEnc, and CSD-INR across all four NODDI parameters (all Holm-adjusted $p<0.0001$). The MAE reductions relative to AMICO exceeded 13\% in each case (Fig.~\ref{fig:noddi_mae}).

\subsection{Feasibility for Peritumoral Tractography}

\begin{figure}[!t]
    \centering
    \includegraphics[width=\columnwidth]{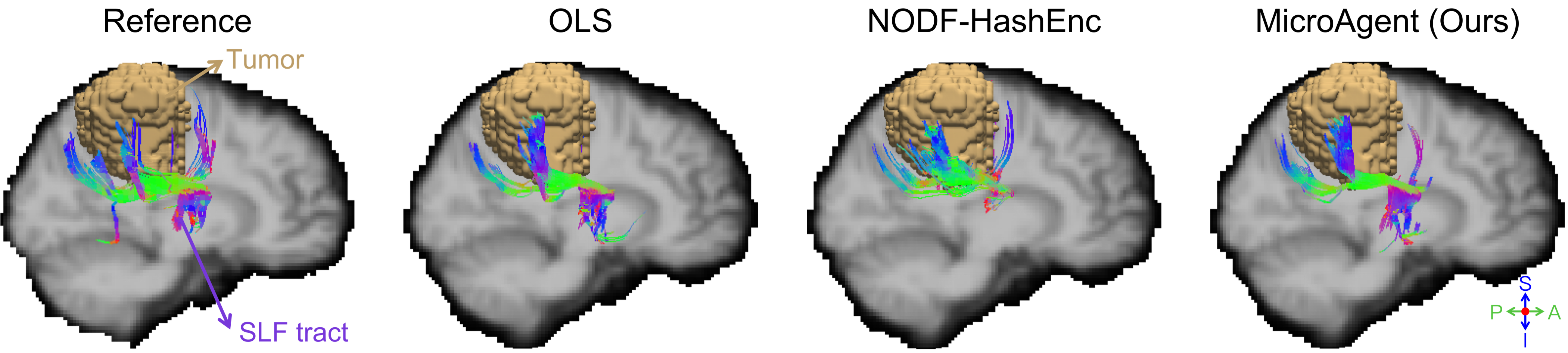}
    \caption{Qualitative comparison of peritumoral white-matter tractography on the Ghent-Tumor dataset. The right superior longitudinal fasciculus (SLF), reconstructed from the estimated diffusion tensors and overlaid on the T1-weighted image, is shown for a representative subject, with the tumor indicated in orange. Tensor estimation was performed using ordinary least squares (OLS) on the full single-shell data (reference, i) and using other methods on fivefold accelerated data (ii--iv), respectively.}
    \label{fig:clinical}
\end{figure}

MicroAgent yielded biologically faithful and clinically usable tractography results from sparsely sampled dMRI data (Fig.~\ref{fig:clinical}). 
Using the estimated diffusion tensors for a downstream tractography task, MicroAgent reconstructed the right superior longitudinal fasciculus from fivefold accelerated data.
The peritumoral tract trajectory reconstructed by MicroAgent more closely matched the full-acquisition reference than those reconstructed using OLS and NODF-HashEnc, while the spatial relationship between the tract and tumor remained clearly visible.

\subsection{Efficiency of Configuration Search}

\begin{figure}[!t]
    \centering
    \includegraphics[width=\columnwidth]{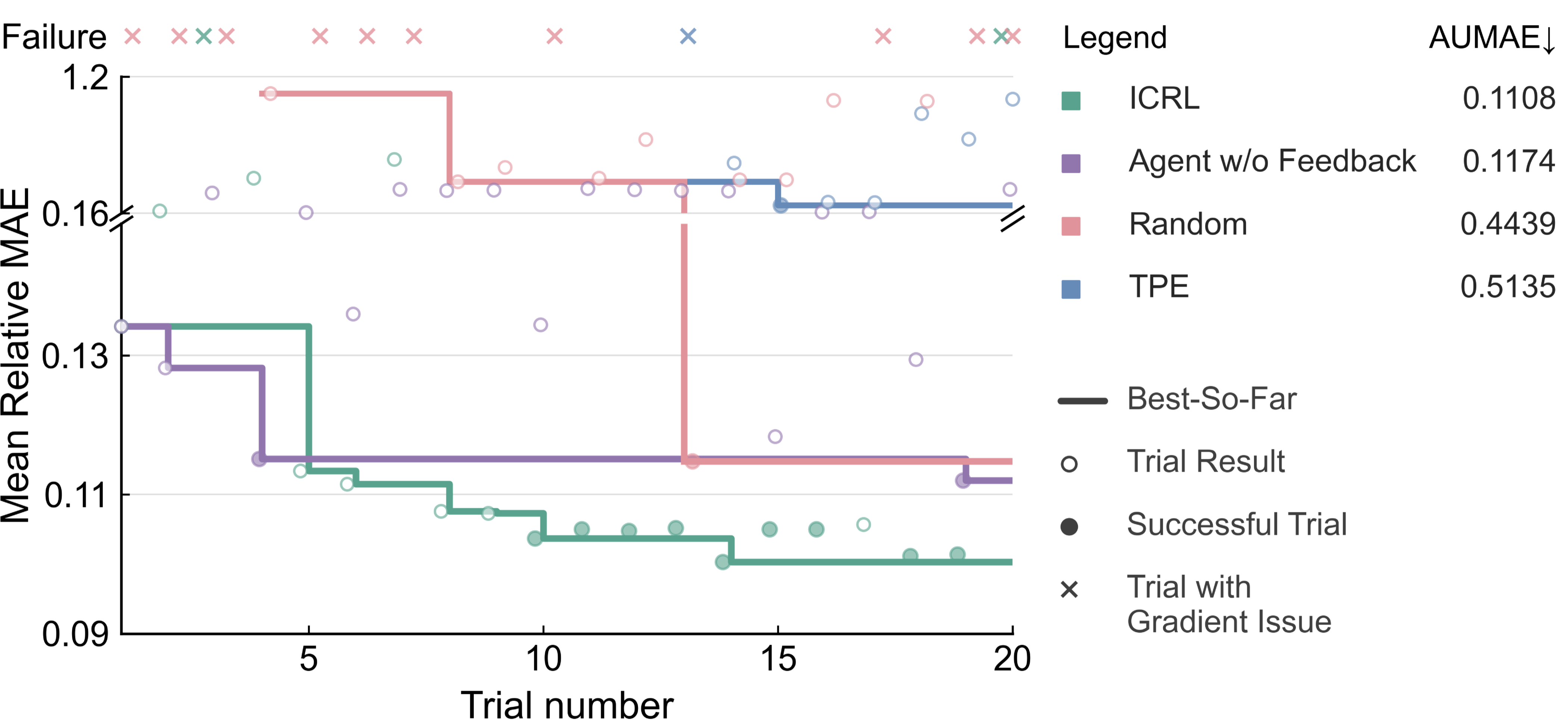}
    \caption{Comparison of configuration-search efficiency on a DTI task using sparsely sampled HCP-3T data. The best-so-far curves trace the lowest mean relative MAE among all valid trials observed up to each trial, and AUMAE is the area under each curve from the first valid trial, with different line colors denoting different methods. Scatter markers represent individual trials, with colors denoting methods and marker styles denoting outcome types. A broken vertical axis is used to display low- and high-error trial results on different scales.}
    \label{fig:search}
\end{figure}

ICRL improved configuration-search efficiency on the sparsely sampled HCP-3T DTI quantification task (Fig.~\ref{fig:search}).
Random Search and the warm-up phase of TPE encountered numerous trials with gradient issues when exploring the large configuration space without prior knowledge of deep-learning design, whereas adaptive TPE reduced such invalid trials but improved the best-so-far MAE slowly while Random Search occasionally reached a low-MAE configuration but remained unstable.
The Planning Agent without feedback identified a low-MAE configuration within the first few trials, but did not consistently generate comparable configurations, and its best-so-far MAE showed little further improvement.
By contrast, ICRL rapidly identified a valid configuration and progressively reduced the best-so-far MAE over subsequent trials, ultimately achieving both the lowest final best-so-far MAE and the lowest AUMAE while producing the largest number of successful trials and thereby providing more high-performing experiences for subsequent skill consolidation.

\subsection{Contribution of Learned Skills}

\begin{figure}[!t]
    \centering
    \includegraphics[width=\columnwidth]{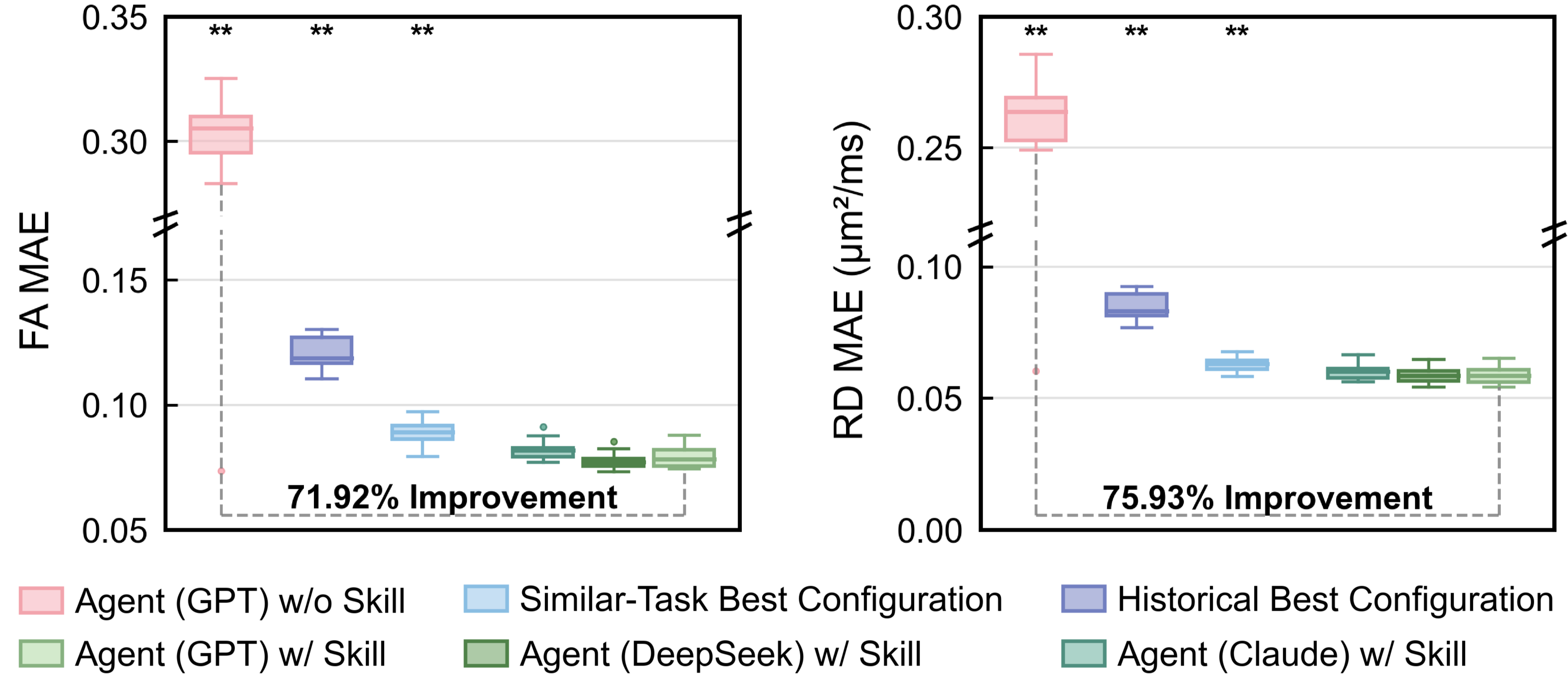}
    \caption{Contribution of learned skills to configuration generation on the 0.96-mm MRes-phantom. Mean absolute errors (MAEs) of fractional anisotropy (FA) and radial diffusivity (RD) relative to the reference are shown for 10 subjects. Configurations were generated by GPT-5.5 without skills; by GPT-5.5, DeepSeek V4 Pro, or Claude Opus 5 with the same learned skills; or obtained by directly reusing the globally best or most similar-task configuration. Percentages denote the MAE reductions achieved by skill-guided GPT-5.5 relative to skill-free GPT-5.5. Asterisks indicate differences between skill-guided GPT-5.5 and the three skill-free or configuration-reuse strategies (two-sided paired Wilcoxon signed-rank tests with Holm correction; $^{**}$Holm-adjusted $p<0.01$).}
    \label{fig:ablation}
\end{figure}

Skills learned through agentic learning were critical for transferring configuration strategies to an unseen acquisition setting.
On the unseen 0.96-mm MRes-phantom, MicroAgent achieved significantly lower FA and RD MAEs than those obtained with the same GPT-5.5 agent without skills or through direct reuse of either the globally best or most similar-task configuration, reducing both MAEs by more than 70\% relative to the skill-free agent (all Holm-adjusted $p<0.01$; Fig.~\ref{fig:ablation}).
When guided by the same learned skills, DeepSeek V4 Pro and Claude Opus 5 achieved FA and RD MAEs similar to those of GPT-5.5.

\subsection{Adaptation to Dataset Characteristics}

\begin{figure}[!t]
    \centering
    \includegraphics[width=\columnwidth]{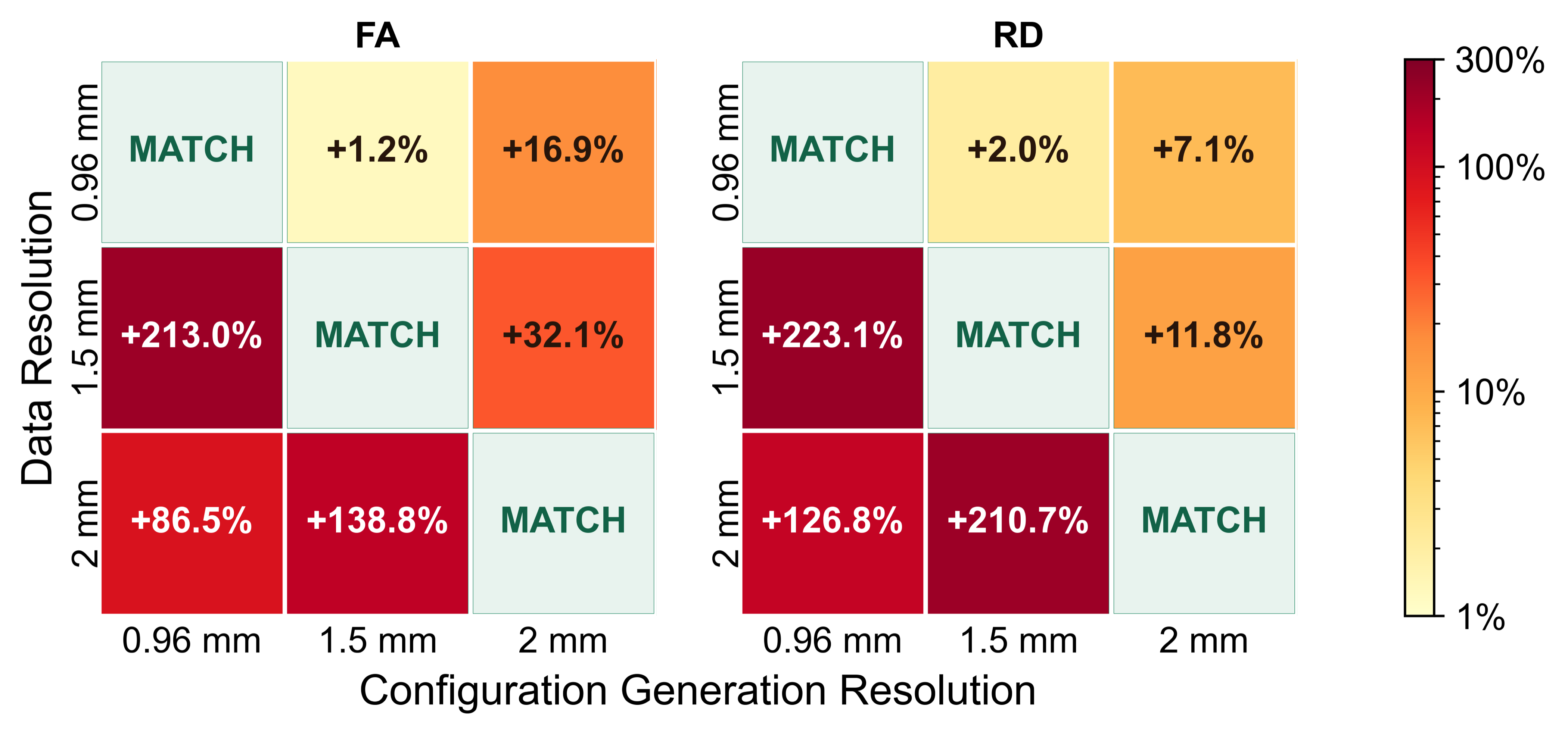}
    \caption{Cross-resolution transfer of configurations generated by MicroAgent on the MRes-phantom. Rows indicate the spatial resolution of the evaluated data, and columns indicate the spatial resolution used to condition configuration generation. Diagonal cells denote matched configurations. Off-diagonal values report the percentage increase in the mean absolute error of the fractional anisotropy (FA) or radial diffusivity (RD) estimates relative to the corresponding error obtained with the matched configuration on the same evaluation data.}
    \label{fig:condition}
\end{figure}

Guided by the learned skills, the Planning Agent generated configurations tailored to the characteristics of the target data. 
Taking spatial resolution as an example, transferring configurations across resolutions degraded performance, with a substantially greater penalty when configurations optimized for finer-resolution data were applied to coarser data than in the reverse direction (Fig.~\ref{fig:condition}).

\section{Discussion}

In this study, we presented MicroAgent, a physics-informed agentic framework for dataset-adaptive configuration of self-supervised microstructure quantification from dMRI. 
It learned transferable configuration skills through multidimensional reward-guided ICRL and cross-task skill consolidation (Fig.~\ref{fig:framework}). 
Under highly accelerated sampling, MicroAgent achieved lower DTI parameter-estimation errors than conventional fitting and self-supervised methods on the unseen CHCP and MRes datasets (Fig.~\ref{fig:dti_map}--\ref{fig:dti_mae} and Table~\ref{tab:mres_dti_mae}), and likewise achieved lower NODDI parameter errors than the evaluated baselines on CHCP (Fig.~\ref{fig:noddi_map}--\ref{fig:noddi_mae}). 
It also showed preliminary feasibility for recovering peritumoral white-matter trajectories from fivefold accelerated Ghent-Tumor data (Fig.~\ref{fig:clinical}). 
Component analyses showed that ICRL improved configuration-search efficiency (Fig.~\ref{fig:search}). 
We demonstrated that the learned skills, rather than skill-free LLM planning or direct configuration reuse, were central to adaptation on unseen data, remained effective across the evaluated LLM backbones (Fig.~\ref{fig:ablation}), and enabled resolution-specific configuration generation (Fig.~\ref{fig:condition}).

MicroAgent shifts the focus of self-supervised microstructure quantification from refining individual networks to learning transferable strategies for configuring them.
Since the introduction of self-supervised microstructure quantification~\cite{dimond}, a growing body of work has explored different network architectures and optimization strategies~\cite{csdinr,nodf,miner}.
MicroAgent instead distills experience from broad configuration searches across heterogeneous acquisition settings into transferable skills. 
For unseen datasets, the Planning Agent combines these skills with dataset metadata and the target diffusion model to jointly select input representations, network architectures, training strategies, and loss functions.

MicroAgent shows advantages in microstructure quantification from sparse dMRI. 
The relatively large external-data errors of MINeR for DTI (Fig.~\ref{fig:dti_mae}) and CSD-INR for NODDI (Fig.~\ref{fig:noddi_mae}) likely reflect a mismatch between configurations optimized for their original datasets and the evaluated acquisition conditions, rather than inferior underlying architectures.
The consistently lower errors of MicroAgent should therefore be attributed to its optimization of the network architecture and other configuration components specifically for each dataset.

MicroAgent benefits from feedback-guided search within tasks and metadata-conditioned skill transfer across tasks. 
The Planning Agent identified promising configurations earlier than Random Search and TPE by drawing on its pretrained deep-learning knowledge. With reward feedback, it achieved more consistent MAE reductions than the same agent without feedback. Together, prior knowledge and reward feedback improved search efficiency and yielded more successful trials (Fig.~\ref{fig:search}).
Learned skills were also essential because the skill-free agent and direct reuse of the globally best configuration performed poorly, showing that neither the LLM alone nor a universal configuration was sufficient.
That MicroAgent outperformed direct reuse of the most similar-task configuration (Fig.~\ref{fig:ablation}) and generated resolution-specific configurations (Fig.~\ref{fig:condition}) further indicated that MicroAgent learned dataset-adaptive configuration rather than merely retrieving historical solutions.
This combination of within-task feedback and cross-task skill transfer may therefore provide a reusable framework for data-adaptive algorithm design in other imaging problems, such as MRI reconstruction~\cite{SSDU} and registration~\cite{hypermorph}.

Several limitations highlight avenues for future research. 
First, MicroAgent currently searches among existing configuration components. 
Future work would enable the agent to develop new components and thereby expand the search space itself.
Second, although the learned skills transferred across the evaluated LLM backbones, their natural-language rules remain difficult for humans to interpret.
Future work should derive more interpretable relationships between configuration choices and performance.
Finally, clinical feasibility was evaluated qualitatively in a single tumor case. 
Validation in larger and more heterogeneous cohorts with quantitative downstream and clinical endpoints would be needed.

\section{Conclusion}

This study presents MicroAgent, a physics-informed agentic framework that learns transferable skills for configuring self-supervised microstructure quantification. MicroAgent achieved accurate quantification from sparsely sampled dMRI across heterogeneous datasets and diffusion models, while component analyses showed that the ICRL-based search was efficient and the resulting consolidated skills were critical for generating dataset-adaptive configurations. MicroAgent provides an agentic learning paradigm for adapting self-supervised quantification to unseen acquisition settings.

\section*{Acknowledgment}

Data were provided [in part] by the Human Connectome Project, WU-Minn-Ox Consortium (HCP-MWU, PI: David Van Essen and Kamil Ugurbil; U54-MH091657) funded by the 16 NIH Institutes and Centers that support the NIH Blueprint for Neuroscience Research, and the McDonnell Center for Systems Neuroscience at Washington University.

Data were provided [in part] by the Chinese Human Connectome Project (CHCP, PI: Jia-Hong Gao) funded by the Beijing Municipal Science \& Technology Commission, Chinese Institute for Brain Research (Beijing), National Natural Science Foundation of China, and the Ministry of Science and Technology of China. 

Data were provided [in part] by the Alzheimer's Disease Neuroimaging Initiative (ADNI, PI: Michael W. Weiner) funded by the National Institute on Aging (National Institutes of Health Grant U19 AG024904).

We gratefully acknowledge the Center for Biomedical Imaging Research at Tsinghua University for its pivotal support in data acquisition.

\section*{Acknowledgments}
This work was supported in part by the National Natural Science Foundation of China (grant number 82302166) and Tsinghua University Startup Fund.

\bibliographystyle{IEEEtran}
\bibliography{references}

\end{document}